\documentclass[11pt,a4paper]{article}

\usepackage{amsmath}
\usepackage{amssymb}
\usepackage{amsfonts}
\usepackage{amsthm}
\usepackage{mathtools}
\usepackage{bm}
\usepackage{cite}
\usepackage{graphicx}
\usepackage{comment}

\usepackage[utf8]{inputenc}
\usepackage[T1]{fontenc}
\usepackage[margin=2.5cm]{geometry}
\usepackage{hyperref}
\hypersetup{
    colorlinks=true,
    linkcolor=blue,
    filecolor=magenta,
    urlcolor=cyan,
    citecolor=red,
}

\numberwithin{equation}{section}

\newtheorem{theorem}{Theorem}[section]

\newtheorem{proposition}[theorem]{Proposition}

\theoremstyle{definition}
\newtheorem{definition}[theorem]{Definition}
\newtheorem{remark}[theorem]{Remark}

\newcommand{\TricomiU}[3]{U\!\left(#1,#2,#3\right)}

\newcommand{\ii}{\mathrm{i}}

\newcommand{\C}{\mathbb{C}}

\usepackage{fancyhdr}

\fancypagestyle{firstpage}{%
  \fancyhf{}
  \fancyfoot[L]{\parbox{\textwidth}{\footnotesize
    Published in \emph{Integral Transforms and Special Functions} (2026).\\
    DOI: \href{https://doi.org/10.1080/10652469.2026.2746503}{10.1080/10652469.2026.2746503}}}%
}

\title{\textbf{The confluent Kelvin atlas: embedding passive Bessel media into Tricomi memory laws}}

\author{
    \textbf{Ivano Colombaro}$^{1,*}$ and \textbf{Marc Tudela-Pi}$^{2,3}$ \\[2ex]
    $^{1}$\small Faculty of Engineering, Free University of Bozen-Bolzano, \\ \small via Bruno Buozzi 1, Bolzano, 39100, Italy \\
    $^{2}\small$ Instituto de Microelectrónica de Barcelona (IMB-CNM), CSIC, \\ \small Bellaterra, 08193, Spain \\
    $^{3}\small$ CIBER-BBN, Instituto de Salud Carlos III, \\ \small Madrid, Spain \\[1ex]
    \small $^{*}$Corresponding author: \texttt{ivano.colombaro@unibz.it}
}

\date{}

\begin{document}

\maketitle
\thispagestyle{firstpage}
\begin{abstract}
Classical Bessel media provide exact passive memory laws for radial diffusion and viscoelastic damping, yet their rigid structure locks high-frequency square-root responses to fixed low-frequency exponents. We demonstrate that these media represent a symmetric trajectory within a broader two-parameter `confluent Kelvin atlas', derived from the exact connection between modified Bessel functions and Tricomi’s confluent hypergeometric function. Off-trajectory Tricomi ratios deform the Kelvin dissipation profile, decoupling the low-frequency memory exponent while preserving the universal high-frequency square-root onset. We derive the asymptotic structure of this deformation, clarify generalized loss factor sign conventions, and provide numerical illustrations of generalized Kelvin profiles and atlas geometry. Finally, we distinguish the Bessel passivity certificate from the broader off-trajectory Stieltjes problem, outlining a route toward full two-edge Gauss-hypergeometric generalizations.
\end{abstract}

\vspace{0.5cm}

\section{Introduction}
\label{sec:intro}

The mathematical modeling of relaxation phenomena, anomalous transport and wave propagation in complex heterogeneous media relies on linear memory kernels \cite{Mainardi2010book, hilfer2000, metzler2003}. In linear viscoelasticity, bioimpedance spectroscopy and non-Markovian transport, a dissipative response is represented by a causal convolution operator \cite{gurtin1962onthelinear, martinsen2011, Kremer2003}. Thermodynamic admissibility constrains the corresponding Laplace-domain functions: positive-realness, complete monotonicity and the Stieltjes property encode passivity, dissipation and spectral realizability as mixtures of elementary relaxation modes \cite{Widder1946Laplace, Hanyga2005acceptable, hanyga2013wavepropagation, Schilling2010bernstein, garrappa2016modelsofdielectric, mainardi2015completemonotonicity}.

A particularly transparent class is provided by the so-called \emph{Bessel media}. These models use modified Bessel functions to construct passive response operators associated with radial diffusion, transient waves and viscoelastic damping \cite{colombaro2017bessel, colombaro2017onthepropagation, colombaro2017transientwaves, colombaro2018besselwseas}. On the imaginary axis ($s=\ii \omega$), the square-root argument \(\sqrt{\ii\omega\tau}\) rotates the response by \(\pi/4\), naturally producing Kelvin functions such as \(\operatorname{ber}_\nu\) and \(\operatorname{bei}_\nu\) \cite{Abramowitz1965handbook, Olver2010NIST}. This gives an exact analytical handle on storage, loss and quality-factor profiles \cite{Colombaro2023Qbessel}.

Despite their mathematical elegance and physical consistency, classical Bessel-based memory laws suffer from an intrinsic structural limitation, namely their asymptotic scales are rigidly coupled. In fact, the single parameter $\nu$
simultaneously governs both the high-frequency onset and the low-frequency power-law memory retention \cite{colombaro2017bessel, colombaro2026Besselbioimpedance}, so the two asymptotic scales cannot be tuned independently. However, complex media such as disordered materials and hierarchical biological tissues routinely exhibit decoupled two-scale regimes \cite{gabriel1996, gabriel1996iii, tarasov2018NoNonlocality}, departing from classical models such as Debye \cite{debye1929}, Cole-Cole \cite{cole1941}, Davidson-Cole \cite{davidson1951} or Havriliak-Negami \cite{havriliak1967}.

To overcome this bottleneck while retaining a connection to thermodynamically admissible Bessel media, recent mathematical developments have pointed toward the broader landscape of confluent hypergeometric functions. 

Recent constructions based on Tricomi's confluent hypergeometric function $\TricomiU{a}{b}{z}$ have introduced two-parameter memory families with passivity properties on specified admissible domains \cite{colombaro2026Tricomi-math} and these results motivate the present construction, but do not automatically imply Stieltjes passivity of the particular ratio \(\mathcal{H}_{a,b}\) introduced below \cite{tricomi1947funzioni, Slater1960confluent, Buchholz1969confluenthypergeometric}.
Within this generalized hypergeometric framework, the two indices $a$ and $b$ are uncoupled: one coordinate establishes the high-frequency asymptotic edge, while the other uniquely determines the low-frequency terminal behavior \cite{tudelapi2026Tricomibioimpedance}. This decoupling effectively breaks the rigid power-law symmetries of classical fractional calculus and classical Mittag-Leffler trajectories \cite{Gorenflo2020mittag, garra2018theprabhakar}. However, while the mathematical foundations of the Tricomi-Stieltjes atlas and its associated Sonine fractional calculus have been recently formalized, a rigorous bridge connecting this generalized two-coordinate space back to the classical, microscopically-validated world of Bessel media and Kelvin functions has remained unexplored.


The purpose of this paper is to give this embedding a precise hypergeometric meaning. We show that the classical Bessel response is an embedded trajectory inside a Tricomi confluent hypergeometric representation. More specifically, the modified Bessel function of the second kind $K_\nu(z)$ can be embedded into the confluent hypergeometric framework via the exact connection formula \cite[Eq.~13.6.6]{Olver2010NIST},
\begin{equation}\label{eq:connection-KU}
K_\nu(z)=\sqrt{\pi}(2z)^\nu e^{-z}
U\!\left(\nu+\frac12,2\nu+1,2z\right) .
\end{equation}

This is the standard Bessel-Tricomi identity obtained from Tricomi's integral representation \cite{tricomi1947funzioni, Slater1960confluent, Erdelyi1953HTF-V1, Olver2010NIST}, setting
\(a=\nu+1/2\), \(b=2\nu+1\) and \(x=2z\) in
\[
U(a,b,x)
=
\frac{1}{\Gamma(a)}
\int_0^\infty e^{-xt}t^{a-1}(1+t)^{b-a-1}\,dt
\]
and using \(t=(u-1)/2\) gives the classical integral representation of \(K_\nu\).

Bessel order $\nu$ is mapped to the line
\begin{equation}\label{eq:bessel_line}
a=\nu+\frac12,\qquad b=2\nu+1=2a,
\end{equation}
and this line will be called the \emph{symmetric Bessel trajectory}. Moving away from it produces a family of Tricomi-based Kelvin deformations. The resulting off-trajectory response should not be oversold as a fully independent two-edge model: as shown below, the high-frequency edge remains \(s^{-1/2}\). Its role is instead to deform the Kelvin loss geometry and to unlock the low-frequency exponent while preserving the square-root onset of the Bessel ratio.

This distinction is important. The present work establishes the \emph{confluent Kelvin atlas}: an exact bridge between passive Bessel media and Tricomi functions. A genuinely fully two-edge generalization, where both the high- and low-frequency exponents are independent while passivity is retained, naturally requires a larger hypergeometric envelope. This is identified in the conclusions as the next step.

The paper is organized as follows. Section~\ref{sec:bessel_review} reviews the classical Bessel response and its Kelvin frequency representation on the complex ray. Section~\ref{sec:tricomi_mapping} derives the exact Bessel-Tricomi connection formula and establishes the asymptotic structure of the off-trajectory Tricomi ratio. Section~\ref{sec:broken_symmetry} introduces the generalized Kelvin functions of Tricomi type, investigating their sign and phase properties along the imaginary axis.
Section~\ref{sec:numerical} illustrates the framework numerically via direct evaluation of the generalized Kelvin functions.
Finally, Section~\ref{sec:conclusions} summarizes the analytical identity of the framework and outlines the outlook toward broader Gauss-hypergeometric memory laws.

\section{The classical benchmark: Bessel media and Kelvin responses}
\label{sec:bessel_review}

\begin{definition}\label{def:bessel_operator}
Let \(s\in\C\setminus(-\infty,0]\) be the Laplace variable and let \(\tau>0\) be a characteristic time. For \(\nu\in(0,1)\), the classical Bessel response operator is
\begin{equation}
\label{eq:bessel_def}
\mathcal{M}_\nu(s)
=
\frac{K_\nu\!\left(\sqrt{s\tau}\right)}
{\sqrt{s\tau}\,K_{\nu-1}\!\left(\sqrt{s\tau}\right)} .
\end{equation}
\end{definition}

This operator is known to be a Stieltjes function in the admissible range \(\nu\in(0,1)\), and therefore admits a positive spectral representation as a continuum of relaxation modes \cite{garrappa2016modelsofdielectric, colombaro2026Besselbioimpedance}. Its asymptotic structure is the essential reference point for what follows.

\begin{proposition}\label{prop:bessel_asymptotics}
The response function $\mathcal{M}_\nu(s)$ exhibits a dual power-law scaling at low and high frequencies, governed by the following asymptotic limits
\begin{align}
\label{eq:bessel_asymp_low}
\mathcal{M}_\nu(s) &\sim \frac{\Gamma(\nu)}{\Gamma(1-\nu)} 2^{2\nu-1} \, (s\tau)^{-\nu}, \quad s \to 0, \\
\label{eq:bessel_asymp_high}
\mathcal{M}_\nu(s) &\sim (s\tau)^{-1/2}, \quad s \to \infty.
\end{align}
\end{proposition}

\begin{proof}
The low-frequency limit follows from
\(K_\mu(z)\sim \frac12\Gamma(\mu)(z/2)^{-\mu}\) for \(\mu>0\), using
\(K_{\nu-1}=K_{1-\nu}\). The high-frequency limit follows from
\(K_\mu(z)\sim\sqrt{\pi/(2z)}e^{-z}\), which cancels in the ratio and leaves
\(z^{-1}=(s\tau)^{-1/2}\).
\end{proof}

\begin{remark}
The model has one tunable anomalous edge, not two. The low-frequency exponent is \(-\nu\), whereas the high-frequency exponent is locked at \(-1/2\) for every \(\nu\). This is the structural symmetry inherited from the radial Bessel construction.
\end{remark}

To evaluate the dissipative profile and energy storage capacity of this medium under harmonic excitation, we project the operator onto the imaginary axis by setting $s = i\omega$, where $\omega > 0$ represents the angular frequency. Due to the square root operator, the complex argument becomes $\sqrt{i\omega\tau} = \sqrt{\omega\tau} e^{i\pi/4}$. This specific phase rotation maps the modified Bessel functions directly onto the family of Kelvin functions of the second kind ($\text{ker}_\nu, \text{kei}_\nu$) \cite{Abramowitz1965handbook, Olver2010NIST}, defined via the relation
\begin{equation}
\label{eq:kelvin_relation}
K_\nu\left(x e^{\ii\pi/4}\right) = e^{\ii \nu \pi/2} \big( \text{ker}_\nu(x) + \ii \, \text{kei}_\nu(x) \big) , \quad x >0 .
\end{equation}

Substituting \eqref{eq:kelvin_relation} into \eqref{eq:bessel_def} yields the complex frequency response $\mathcal{M}_\nu(i\omega)$, which can be decomposed in its real and imaginary components
\begin{equation}
\label{eq:bessel_frequency}
\mathcal{M}_\nu(\ii\omega)
=
\frac{(1+\ii)}{\sqrt{2\omega\tau}}
\frac{\operatorname{ker}_\nu(\sqrt{\omega\tau})
+\ii\,\operatorname{kei}_\nu(\sqrt{\omega\tau})}
{\operatorname{ker}_{\nu-1}(\sqrt{\omega\tau})
+\ii\,\operatorname{kei}_{\nu-1}(\sqrt{\omega\tau})}.
\end{equation}

For passive relaxation or impedance-like conventions, the loss factor is usually taken as a positive quantity. In our case, since
\(
(\ii\omega\tau)^{-1/2}
=
(\omega\tau)^{-1/2}e^{-\ii\pi/4},
\)
the imaginary part of the high-frequency response is negative and we therefore define
\begin{equation}
\label{eq:q_factor_def}
Q^{-1}(\omega)
=
-\frac{\Im\{\mathcal{M}_\nu(\ii\omega)\}}
{\Re\{\mathcal{M}_\nu(\ii\omega)\}}.
\end{equation}
Using the absolute loss tangent when a different sign convention is adopted would lead to the same result in \eqref{eq:q_factor_def}.

It is worth remarking that \eqref{eq:kelvin_relation} involves Kelvin functions of second kind, $\operatorname{ker}_\nu$ and $\operatorname{kei}_\nu$, associated with $K_\nu$. This contrasts with Kelvin functions of first kind $\operatorname{ber}_\nu$ and $\operatorname{bei}_\nu$, associated with $I_\nu$,
which appear in the quality factor derivation of  \cite{Colombaro2023Qbessel}.
The two families arise from the same radial diffusion geometry but from opposite branches of the modified Bessel theory.

\section{The Bessel-Tricomi embedding}
\label{sec:tricomi_mapping}

In this section, we establish the formal dictionary between classical radial Bessel operators and confluent hypergeometric space. To do so, we embed the one-dimensional parameter space of the order $\nu$ into the two-dimensional landscape governed by Tricomi confluent hypergeometric function $\TricomiU{a}{b}{z}$.


The bridge between modified Bessel functions of the second kind and confluent hypergeometric functions is rooted in the canonical integral representations of the Bateman manuscript project \cite{Erdelyi1953HTF-V1, Olver2010NIST}. Specifically, for an arbitrary complex argument $z$ with $\Re\{z\} > 0$, the function $K_\nu(z)$ can be identically mapped onto Tricomi function via the following structural identity \eqref{eq:connection-KU}.

While the connection between $K_\nu(z)$ and Tricomi function via  identity~\eqref{eq:connection-KU} is classical and documented in~\cite[Eq.~13.6.6]{Olver2010NIST}, the contribution of this section is to show that the specific ratio defining the Bessel response operator $M_\nu(s)$ maps exactly onto a Tricomi ratio with the constrained  parameter structure $b = 2a$. This algebraic constraint, established in the following Proposition~\ref{prop:bessel_ratio_tricomi}, is the key structural  observation: it gives the Bessel order $\nu$ a geometric meaning in the $(a,b)$-plane and identifies the classical model as a one-dimensional trajectory inside a two-dimensional hypergeometric landscape, rather than  as an isolated transcendental operator.


\begin{proposition}\label{prop:bessel_ratio_tricomi}
The classical transcendental Bessel response function $\mathcal{M}_\nu(s)$ is exactly equivalent to the following ratio of phase-rotated and scaled Tricomi functions
\begin{equation}
\label{eq:bessel_ratio_tricomi_form}
\mathcal{M}_\nu(s)
=
2
\frac{
U\!\left(\nu+\frac12,2\nu+1,2\sqrt{s\tau}\right)
}{
U\!\left(\nu-\frac12,2\nu-1,2\sqrt{s\tau}\right)
}.
\end{equation}
\end{proposition}

\begin{proof}
Applying~\eqref{eq:connection-KU} to \(K_\nu(z)\) and \(K_{\nu-1}(z)\) in \eqref{eq:bessel_def}, with \(z=\sqrt{s\tau}\), we find that the exponential and power prefactors cancel, leaving the factor \(2\).
\end{proof}

As mentioned in the introductory Sect.~\ref{sec:intro}, the exact map is
\eqref{eq:bessel_line} and it represents the {symmetric Bessel trajectory} in the \((a,b)\)-plane.

\subsection{The confluent Kelvin atlas}

The preceding identity motivates the off-trajectory generalized Tricomi ratio
\begin{equation}
\label{eq:generalized_tricomi_op}
\mathcal{H}_{a,b}(s)
=
2
\frac{
U\!\left(a,b,2\sqrt{s\tau}\right)
}{
U\!\left(a-1,b-2,2\sqrt{s\tau}\right)
},
\end{equation}
which reduces to \(\mathcal{M}_\nu\) on \(b=2a\). We call \eqref{eq:generalized_tricomi_op} the \emph{confluent Kelvin atlas}, because it keeps the Kelvin square-root geometry but allows the Tricomi indices to move away from the Bessel line.

\begin{proposition}\label{prop:broken_asymptotics}
Let $a > 1/2$ and $1 < b < \min(3, 2a + 1)$. Then, the off-trajectory Tricomi response operator $\mathcal{H}_{a,b}(s)$ exhibits the following decoupled asymptotic power laws with respect to the complex Laplace variable $s$
\begin{align}
\label{eq:tricomi_asymp_low}
\mathcal{H}_{a,b}(s) &\sim 2\, \frac{\Gamma(b-1)\Gamma(a-b+2)}{\Gamma(a)\Gamma(3-b)} \left(2\sqrt{s\tau}\right)^{1-b}, & s \to 0, \\
\label{eq:tricomi_asymp_high}
\mathcal{H}_{a,b}(s) &\sim (s\tau)^{-1/2}, & s \to \infty.
\end{align}
\end{proposition}

\begin{proof}
To evaluate the asymptotic limits, we introduce the scaling variable $z = 2\sqrt{s\tau}$, so that the response operator is expressed as
\begin{equation*}
\mathcal{H}_{a,b}(s) = 2 \frac{\TricomiU{a}{b}{z}}{\TricomiU{a-1}{b-2}{z}}.
\end{equation*}

For the low-frequency limit $s \to 0$, we analyze the behaviour of the ratio as $z \to 0$. The small-argument asymptotic behaviour of the confluent hypergeometric function $\TricomiU{A}{B}{z}$ depends strictly on the sign of its second parameter $B$, as it is dominated by a singular algebraic term if $B > 1$, and by a constant term if $B < 1$. 

Applying this property to the numerator $\TricomiU{a}{b}{z}$, the condition $b > 1$ ensures that the second parameter is greater than $1$, yielding the leading-order singular behaviour
\begin{equation*}
\TricomiU{a}{b}{z} \sim \frac{\Gamma(b-1)}{\Gamma(a)} z^{1-b}, \quad z \to 0.
\end{equation*}
Conversely, for the denominator $\TricomiU{a-1}{b-2}{z}$, the constraint $b < 3$ implies that its second parameter satisfies $b-2 < 1$. Therefore, the denominator converges to its finite constant leading term
\begin{equation*}
\TricomiU{a-1}{b-2}{z} \sim \frac{\Gamma(1-(b-2))}{\Gamma((a-1)-(b-2)+1)} = \frac{\Gamma(3-b)}{\Gamma(a-b+2)}, \quad  z \to 0.
\end{equation*}
Combining these two expansions into the ratio and substituting back $z = 2\sqrt{s\tau}$ leads directly to the low-frequency scaling stated in \eqref{eq:tricomi_asymp_low}, namely $(\mathcal{H}_{a,b}(s)\propto(s\tau)^{(1-b)/2}$ in the Laplace domain.

For the high-frequency limit $s \to \infty$, we examine the large-argument behavior $z \to \infty$. In this regime, Tricomi's function satisfies the universal single-term algebraic expansion $\TricomiU{A}{B}{z} \sim z^{-A}$, regardless of the value of $B$. Applying this to both the numerator and the denominator, we obtain:
\begin{equation*}
\mathcal{H}_{a,b}(s) \sim 2 \, \frac{z^{-a}}{z^{-(a-1)}} = 2 z^{-1}.
\end{equation*}
Recalling that $z = 2\sqrt{s\tau}$, the substitution yields
\begin{equation*}
\mathcal{H}_{a,b}(s) \sim 2 \left(2\sqrt{s\tau}\right)^{-1} = (s\tau)^{-1/2},
\end{equation*}
which completes the proof and matches the universal high-frequency law in \eqref{eq:tricomi_asymp_high}.
\end{proof}

\begin{remark}
\label{rem:parameter_range_motivation}
The parameter restriction $1 < b < \min(3, 2a+1)$ in 
Proposition~\ref{prop:broken_asymptotics} is not merely a 
technical convenience, but reflects a regime compatible with the asymptotic requirements commonly associated with passive memory models, identifying a particularly simple anomalous-memory regime of the Tricomi ratio.
The condition $b > 1$ ensures that the low-frequency exponent $1 - b < 0$, so that $H_{a,b}(s)$ diverges as 
$s \to 0$, consistently with a non-integrable memory kernel and a 
genuine anomalous relaxation plateau. The condition $b < 3$ ensures 
that the denominator $U(a-1, b-2, z)$ converges to a finite, nonzero 
constant as $z \to 0$, which is the regime where the two asymptotic 
scales of numerator and denominator decouple cleanly into a pure 
power-law ratio. The additional restriction $b<2a+1$, together with the preceding bounds, keeps the arguments of the Gamma functions in the asymptotic prefactor away from their poles in the stated parameter domain.
These three conditions identify the parameter window in which 
the confluent Kelvin atlas produces well-defined, physically 
interpretable one-edge memory laws. The full piecewise asymptotic 
structure for arbitrary $b$ is established in 
Proposition~\ref{prop:full_piecewise} below.
\end{remark}

\begin{remark}\label{rem:honest_symmetry_breaking}
The deformation \eqref{eq:generalized_tricomi_op} does not unlock both asymptotic edges. It unlocks the low-frequency power law \(z^{1-b}\), equivalently the Laplace-domain exponent \((1-b)/2\), while preserving the universal high-frequency square-root edge. This is precisely why the construction should be understood as a {confluent Kelvin atlas}, not as a fully independent two-edge memory family.
\end{remark}

\begin{remark}\label{rem:passivity_scope}
The Bessel trajectory \(b=2a\) inherits the known Stieltjes certificate of \(\mathcal{M}_\nu\). Away from this trajectory, the expression \(\mathcal{H}_{a,b}\) is an analytically natural Tricomi deformation, but its Stieltjes property is not automatic from the positivity of \(U(a,b,z)\) alone. A global passive domain for \(\mathcal{H}_{a,b}\) requires a direct Stieltjes-Perron analysis of
\[
-\frac{1}{\pi}\Im\{\mathcal{H}_{a,b}(-x+\ii0^+)\}.
\]
Accordingly, the present paper separates the exact embedding and asymptotic mechanism from any unproved global passivity claim.
\end{remark}


\begin{proposition}
\label{prop:full_piecewise}
Let $a > 1$ and $b > 1$. 
The following asymptotic classification applies to the full ratio $\mathcal{H}_{a,b}(s)$, as $s \to 0$, with $z = 2\sqrt{s\tau}$. The off-trajectory deformation corresponds to \(b\neq2a\), while \(b=2a\) recovers the Bessel benchmark.

\begin{enumerate}
    \item[(i)] \textbf{Range $1 < b < 3$}:
    \begin{equation}
        \mathcal{H}_{a,b}(s) \sim 
        2\,\frac{\Gamma(b-1)\,\Gamma(a-b+2)}{\Gamma(a)\,\Gamma(3-b)}
        \left(2\sqrt{s\tau}\right)^{1-b},
        \label{eq:case1}
    \end{equation}
    with low-frequency exponent $1-b \in (-2,0)$ in the scaled variable \(z\), equivalently \((1-b)/2\in(-1,0)\) in the Laplace variable s. This is the range covered by Proposition~\ref{prop:broken_asymptotics}.

    \item[(ii)] \textbf{Case $b = 3$}: the denominator $U(a-1,1,z)$ develops 
    a logarithmic singularity~\cite[Eq.~13.2.19]{Olver2010NIST}, yielding
    \begin{equation}
        \mathcal{H}_{a,3}(s) \sim 
        -\frac{2}{a-1}\,
        \frac{\left(2\sqrt{s\tau}\right)^{-2}}{\log\!\left(2\sqrt{s\tau}\right)},
        \label{eq:case_b3}
    \end{equation}
    a logarithmically corrected power-law transition.

    \item[(iii)] \textbf{Range $b > 3$}: both $U(a,b,z)$ and 
    $U(a-1,b-2,z)$ are dominated by algebraically singular terms 
    as $z \to 0$~\cite[Eqs.~13.2.16,~13.2.18]{Olver2010NIST}, and their 
    ratio yields the universal leading behavior
    \begin{equation}
        \mathcal{H}_{a,b}(s) \sim 
        \frac{2(b-2)(b-3)}{a-1}
        \left(2\sqrt{s\tau}\right)^{-2},
        \label{eq:case_b_gt3}
    \end{equation}
    independently of $b$, with the prefactor expressed via 
    $\Gamma(b-1) = (b-2)(b-3)\,\Gamma(b-3)$.

\end{enumerate}
In all cases, the high-frequency behavior remains 
$\mathcal{H}_{a,b}(s) \sim (s\tau)^{-1/2}$ as $s \to \infty$, 
independently of $b$.
\end{proposition}

\begin{proof}
The proof follows from the standard small-$z$ expansions of Tricomi function $U(A,B,z)$ as tabulated in~\cite[§13.2]{Olver2010NIST}, applied separately to the numerator $U(a,b,z)$ and denominator $U(a-1,b-2,z)$ of~\eqref{eq:generalized_tricomi_op}.
The dominant behavior of each factor is determined by whether its second parameter is greater than, equal to, or less than $1$, and whether it coincides with an integer value triggering logarithmic corrections. We detail each case.

\textit{Cases (i) and (iii), numerator.} For $b > 1$, the 
second parameter of the numerator satisfies $b > 1$, so by~\cite[Eq.~13.2.18]{Olver2010NIST}, we have
\begin{equation}
    U(a,b,z) \sim \frac{\Gamma(b-1)}{\Gamma(a)}\,z^{1-b}, 
    \quad z \to 0.
    \label{eq:num_expansion}
\end{equation}

\textit{Case (i), $1 < b < 3$, denominator.} The second parameter $b-2 \in (-1,1)$, so the denominator converges to a finite constant, namely
\begin{equation}
    U(a-1,b-2,z) \sim \frac{\Gamma(3-b)}{\Gamma(a-b+2)}, 
    \quad z \to 0.
\end{equation}
Taking the ratio and substituting $z = 2\sqrt{s\tau}$ 
yields~\eqref{eq:case1}, that equals \eqref{eq:tricomi_asymp_low}.

\textit{Case (ii), $b = 3$, denominator.} The second parameter equals $1$. By~\cite[Eq.~13.2.19]{Olver2010NIST}, we have
\begin{equation}
    U(a-1,1,z) \sim -\frac{1}{\Gamma(a-1)}\log z, \quad z \to 0,
\end{equation}
so that the numerator behaves as $\Gamma(2)/\Gamma(a)\,z^{-2} = 
z^{-2}/\Gamma(a)$. Using $\Gamma(a) = (a-1)\Gamma(a-1)$ and taking 
the ratio yields~\eqref{eq:case_b3}.

\textit{Case (iii), $b > 3$, denominator.} The second 
parameter $b-2 > 1$, so by~\cite[Eq.~13.2.18]{Olver2010NIST}
\begin{equation}
    U(a-1,b-2,z) \sim \frac{\Gamma(b-3)}{\Gamma(a-1)}\,z^{3-b}, 
    \quad z \to 0.
\end{equation}
Forming the ratio with the numerator~\eqref{eq:num_expansion}
\begin{equation}
    \mathcal{H}_{a,b}(s) \sim 
    2\,\frac{\Gamma(b-1)\,\Gamma(a-1)}{\Gamma(a)\,\Gamma(b-3)}\,z^{-2}
    = \frac{2\,\Gamma(b-1)}{(a-1)\,\Gamma(b-3)}\,z^{-2}.
\end{equation}
Applying $\Gamma(b-1) = (b-2)(b-3)\,\Gamma(b-3)$, we obtain~\eqref{eq:case_b_gt3}.
For the integer case \(b=4\), the denominator has second parameter \(b-2=2\), for which\cite[Eq.~13.2.17]{Olver2010NIST} gives the same leading algebraic term \(z^{-1}/\Gamma(a-1)\), but logarithmic terms are subleading and do not alter the leading-order ratio.

The high-frequency behavior $\mathcal{H}_{a,b}(s)\sim(s\tau)^{-1/2}$ for all $b$ follows from $U(A,B,z)\sim z^{-A}$ as $z\to\infty$ \cite[Eq.~13.7.3]{Olver2010NIST}, as in the proof of Proposition~\ref{prop:broken_asymptotics}.
\end{proof}

\begin{remark}\label{rem:b2}
    It is interesting to notice that for \(b=2\), \textit{(i)} gives \(H_{a,2}(s)\sim 2z^{-1}=(s\tau)^{-1/2}\) and, in this special case the low- and high-frequency exponents coincide, although logarithmic corrections may occur at subleading order.
\end{remark}

\section{Generalized Kelvin functions and loss geometry}
\label{sec:broken_symmetry}

\subsection{Generalized Kelvin functions of Tricomi type}

The classical Kelvin functions arise from evaluating \(K_\nu\) on the ray \(xe^{\ii\pi/4}\). In the Tricomi atlas, the corresponding objects are the real and imaginary components of \(U(a,b,z)\) on the same ray.

\begin{definition}\label{def:gen_kelvin}
Let $x \in \mathbb{R}^+$ be a scaled frequency variable. For independent real parameters $a$ and $b$, the {generalized Kelvin functions of Tricomi type}, denoted respectively as $\mathcal{U}_{R}(a,b;x)$ and $\mathcal{U}_{I}(a,b;x)$, are defined as the real and imaginary components of Tricomi confluent hypergeometric function evaluated along the $\pi/4$ ray
\begin{equation}
\label{eq:gen_kelvin_def}
\TricomiU{a}{b}{x e^{\ii\pi/4}} = \mathcal{U}_{R}(a,b;x) + \ii \, \mathcal{U}_{I}(a,b;x).
\end{equation}
\end{definition}
Unlike classical Kelvin functions, which are bound to a single index $\nu$, the functions $\mathcal{U}_{R}$ and $\mathcal{U}_{I}$ possess a dual-parameter modulation matrix. This algebraic freedom allows them to distort the underlying phase geometry independently of the argument's magnitude.

\begin{proposition}\label{prop:generalized_harmonic_response}
The complex frequency response of the generalized uncoupled medium is given by the algebraic expression
\begin{equation}
\label{eq:gen_frequency_resolved}
\mathcal{H}_{a,b}(\ii\omega) = 2 \, \frac{\mathcal{U}_{R}(a,b;\Omega) + \ii\,\mathcal{U}_{I}(a,b;\Omega)}{\mathcal{U}_{R}(a-1,b-2;\Omega) + \ii\,\mathcal{U}_{I}(a-1,b-2;\Omega)},
\end{equation}
where $\Omega = 2\sqrt{\omega\tau}$ represents the non-dimensional frequency scale, and consequently $2\sqrt{\ii\omega\tau} = \Omega e^{\ii \pi/4}$.
\end{proposition}

\begin{proof}
The result follows immediately by setting $s = \ii\omega$ in the generalized operator definition \eqref{eq:generalized_tricomi_op}, separating the numerator and denominator into their respective complex components via Eq.~\eqref{eq:gen_kelvin_def}, and substituting the scaled frequency parameter $\Omega = 2\sqrt{\omega\tau}$.
\end{proof}

\subsection{Phase geometry and sign properties on the complex ray}

\begin{definition}
Considering the scaled frequency parameter $\Omega := 2\sqrt{\omega\tau}$, let us define the cross-component determinants
\begin{align}
\label{eq:determinant_delta_r}
\Delta_R(\Omega)
&=
\mathcal{U}_{R}(a,b;\Omega)\mathcal{U}_{R}(a-1,b-2;\Omega)
+
\mathcal{U}_{I}(a,b;\Omega)\mathcal{U}_{I}(a-1,b-2;\Omega),
\\
\label{eq:determinant_delta_i}
\Delta_I(\Omega)
&=
\mathcal{U}_{I}(a,b;\Omega)\mathcal{U}_{R}(a-1,b-2;\Omega)
-
\mathcal{U}_{R}(a,b;\Omega)\mathcal{U}_{I}(a-1,b-2;\Omega).
\end{align}
\end{definition}

Then, it is straightforward to compute
\begin{equation}
\frac{\Im\big\{\mathcal{H}_{a,b}(\ii\omega)\big\}}
{\Re\big\{\mathcal{H}_{a,b}(\ii\omega)\big\}}
=
\frac{\Delta_I(\Omega)}{\Delta_R(\Omega)}.
\end{equation}

On the complex ray $s = i\omega$, the arguments of the confluent hypergeometric functions govern the phase rotation of the response. In order to characterize the relative weight of the real and imaginary parts of the off-trajectory Tricomi ratio, we define the analytical phase ratio
\begin{equation}
\mathcal{Q}^{-1}(\omega) = -\frac{\Delta_{I}(2\sqrt{\omega\tau})}{\Delta_{R}(2\sqrt{\omega\tau})}
= -\frac{\Im\big\{\mathcal{H}_{a,b}(\ii\omega)\big\}}
{\Re\big\{\mathcal{H}_{a,b}(\ii\omega)\big\}}
\end{equation}
where $\Delta_{R}$ and $\Delta_{I}$ are the real and imaginary combinations defined in \eqref{eq:determinant_delta_r} and \eqref{eq:determinant_delta_i}. This ratio measures the geometric deformation of the generalized Kelvin profiles when the indices depart from the symmetric trajectory $b=2a$.

\begin{remark}\label{rem:q_factor_deformation}
Changing \(b\) away from the Bessel line \(b=2a\) changes the low-frequency exponent and deforms the intermediate Kelvin loss geometry. It does not change the high-frequency limit, which remains governed by \(e^{-\ii\pi/4}\). Thus the role of \(b\) is not to alter the square-root onset, but to reshape the memory retention and the transition into it.
\end{remark}

\section{Numerical results and discussion}
\label{sec:numerical}

In this section, we provide a quantitative numerical illustration of the confluent Kelvin atlas framework formulated in the previous sections. The generalized Kelvin functions of Tricomi type and the corresponding frequency responses are computed directly from the exact algebraic representations using stable hypergeometric evaluation algorithms.

\begin{figure}[htbp]
\centering
\includegraphics[width=0.9\textwidth]{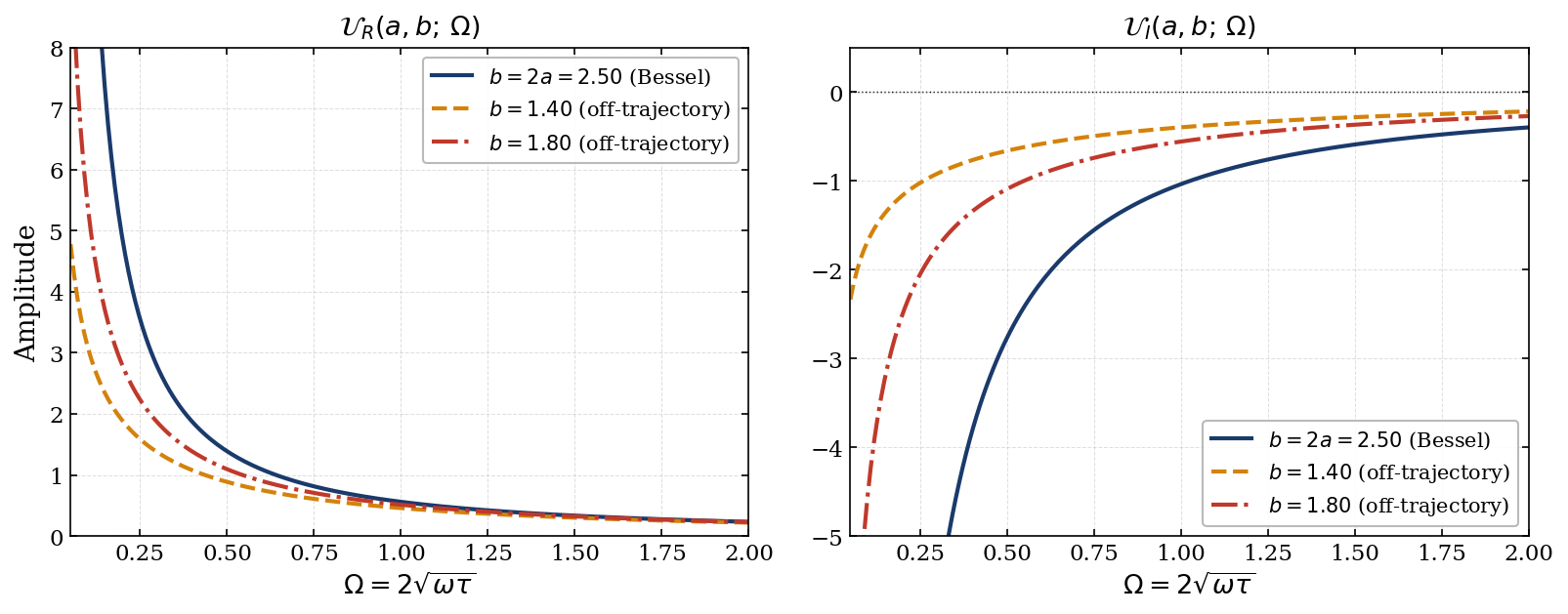}
\caption{Generalized Kelvin functions of Tricomi type $\mathcal{U}_R(a,b;\Omega)$ and $\mathcal{U}_I(a,b;\Omega)$ for $a=1.25$ and different values of $b$, compared with the symmetric Bessel benchmark $b=2a=2.50$.}
\label{fig:kelvin_functions}
\end{figure}

We first evaluate the behaviour of the real and imaginary components $\mathcal{U}_R(a,b;\Omega)$ and $\mathcal{U}_I(a,b;\Omega)$ defined along the $\pi/4$ complex ray in Definition~\ref{def:gen_kelvin}. \figurename~\ref{fig:kelvin_functions} illustrates the generalized Tricomi-Kelvin components as a function of the scaled frequency variable $\Omega $, and how they are deformed away from the Bessel line. The deformation changes the low-frequency amplitude and phase profile while preserving the common confluent square-root geometry.

All numerical evaluations of Tricomi's confluent hypergeometric 
function $U(a,b,z)$ for complex arguments were performed in Python 
using \texttt{mpmath.hyperu}, which supports arbitrary-precision 
arithmetic \cite{mpmath}. A working precision of 60 significant 
decimal digits (\texttt{mp.dps = 60}) was adopted. Numerical 
stability was verified by repeating the calculations at 30, 60
and 100 decimal digits and confirming that the plotted curves 
remained unchanged within graphical resolution. The source code 
used to generate \figurename~\ref{fig:kelvin_functions} is publicly available at \cite{colombaro2026GitHubKU}.

The numerical results show that departing from the symmetric Bessel trajectory $b=2a$, represented by the solid blue line, preserves the structural damped-oscillatory nature inherited from the confluent hypergeometric core, while introducing a controlled amplitude and phase modulation.
For \(a=1.25\), the choices \(b=2.50\), \(1.80\), and \(1.40\) correspond to different low-frequency exponents \((1-b)/2\) in the Laplace variable, namely \(-0.75\), \(-0.40\), and \(-0.20\), while the high-frequency exponent remains fixed at \(-1/2\).

The numerical example in \figurename~\ref{fig:kelvin_functions} illustrates the main advantage of the off-trajectory construction. While the classical Bessel model links the low-frequency memory exponent to its single trajectory parameter, the Tricomi deformation introduces an additional degree of freedom to modify the low-frequency retention and the intermediate amplitude-phase profile while preserving the universal high-frequency square-root asymptotics. Thus, the second parameter does not provide a fully independent two-edge law, but enlarges the class of memory responses that can be represented within the same confluent framework.

\section{Conclusions and outlook}
\label{sec:conclusions}

We have established an exact analytical bridge between classical Bessel ratios and Tricomi confluent hypergeometric functions. The central result is that the modified Bessel response is the restriction of a more general Tricomi ratio to the symmetric trajectory $b=2a$ in the parameter space. 
This gives the Bessel order \(\nu\) a geometric interpretation inside the \((a,b)\)-plane and explains why the classical model combines a tunable low-frequency exponent with a universal high-frequency square-root edge.

The asymptotic analysis of $\mathcal{H}_{a,b}(s)$ establishes two complementary results. Within the physically motivated range $1 < b < \min(3,2a+1)$ of Proposition~\ref{prop:broken_asymptotics}, departing from the Bessel line unlocks the low-frequency scaling exponent, governed by $1-b$, while the universal high-frequency square-root onset $(s\tau)^{-1/2}$ is preserved. 
Proposition~\ref{prop:full_piecewise} provides the complete piecewise  extension of this result in \(b>1\) for \(a>1\). Within \(1<b<3\), in the scaled variable $z$ the leading behavior is \(z^{1-b}\), with the special case \(b=2\) giving the same square-root exponent at both frequency edges, as discussed in Remark \ref{rem:b2}. At \(b=3\), logarithmic corrections arise, while for \(b>3\), the ratio exhibits the universal \(z^{-2}\) leading behavior, scaling with explicit prefactor $2(b-2)(b-3)/(a-1)$, independently of $b$.
Furthermore, we have separated this exact structural dictionary from global passivity claims, noting that a rigorous Stieltjes certificate for the off-trajectory ratio requires a dedicated analysis of the corresponding Stieltjes-Perron inversion kernel on the negative real axis.

From a modeling perspective, the main advantage of the confluent Kelvin atlas is the separation between the classical Bessel geometry and the freedom to reshape the low-frequency memory regime. This provides a structured intermediate model between the rigid one-parameter Bessel response and more general hypergeometric memory laws: the Bessel trajectory supplies an exact and passive benchmark, whereas off-trajectory deformations provide additional flexibility in amplitude, phase and low-frequency scaling. At the present stage, this flexibility should be regarded as a structural and analytical extension rather than as a general passivity-certified model, since the Stieltjes property away from the Bessel trajectory remains to be established.

The natural and more ambitious mathematical extension of this work would consist in embedding the present confluent framework into a larger Gauss-hypergeometric envelope. Consider the ratio of Gauss hypergeometric functions $_2F_1(a,b;c;z)$, which possesses three independent parameters. This broader family provides the necessary analytical degrees of freedom to decouple both the low- and high-frequency exponents independently, while maintaining a structurally trackable framework for thermodynamic passivity. 

The value of this Gauss-hypergeometric generalization lies in its role as a grand unified framework for memory laws.
On one hand, at the level of the differential equation, an appropriate confluence of the Gauss hypergeometric equation produces Kummer’s confluent equation. The elementary scaled limit of \({}_2F_1\) yields \({}_1F_1\), whereas Tricomi’s \(U\) arises as the second canonical confluent solution. A future Gauss-hypergeometric ratio can therefore be constructed so that an appropriate confluent limit reproduces the present \(U\)-based atlas.
On the other hand, by mapping the variable $z$ to a negative fractional power of the Laplace variable and tuning the parameters, the $_2F_1$ representation is known to match the series expansions of the Prabhakar kernel and the Havriliak--Negami dielectric response. In this sense, the present Bessel-Tricomi construction provides the exact classical anchor on the confluent level, while the future Gauss framework will supply the full two-edge passive generalization, establishing a systematic dictionary between classical differential operators and non-local memory kernels.

\section*{Acknowledgments}
The authors would like to thank the anonymous reviewer for the valuable comments and suggestions, which helped improve the clarity and quality of this manuscript.

The authors acknowledge the use of ChatGPT (GPT-4o, OpenAI) for language editing and text rephrasing during the preparation of the manuscript. This tool was used exclusively to improve readability and clarity, and the authors assume full accountability for the final content of the article.

\noindent The work of I. C. has been carried out in the framework of the activities of the Italian National Group of Mathematical Physics (GNFM), INdAM.

\section*{Disclosure statement}
No potential conflict of interest was reported by the authors.
\bibliographystyle{unsrt}
\bibliography{bib-fract}

\end{document}